\documentclass[
    aps,
    prl,
    reprint,
    superscriptaddress,
    amsmath,
    amssymb,
    floatfix
]{revtex4-2}

\usepackage{graphicx}       
\usepackage{booktabs}       
\usepackage{microtype}      
\usepackage{hyperref}       

\usepackage{xcolor}         

\newcommand{\GGG}{\ensuremath{\mathrm{GdGa}_{0.32}\mathrm{Ge}_{1.39}}}
\newcommand{\SFig}{Fig.~S}
\newcommand{\STab}{Table~S}

\begin{document}

\title{Robust RKKY-like Magnetism in a Dense-Moment Metal with Nonmagnetic-Site Disorder}

\author{Wenbo Han}
\author{Xuhao Zhang}
\author{Ziming Wu}
\author{Mengyu Gao}
\author{Yunong Wang}
\affiliation{Institute for Quantum Science, School of Physical Science and Technology,  Soochow University, Suzhou 215006, China}

\author{Gang Li}
\affiliation{Beijing National Laboratory for Condensed Matter Physics, Institute of Physics, Chinese Academy of Sciences, Beijing 100190, China}

\author{Han Ge}
\author{Liusuo Wu}
\affiliation{Department of Physics \& State Key Laboratory of Quantum Functional Materials, Southern University of Science and Technology, Shenzhen 518055, China}

\author{Jie-Xiang Yu}
\email{jxyu@suda.edu.cn}
\author{Zhenzhong Shi}
\email{zzshi@suda.edu.cn}
\affiliation{Institute for Quantum Science, School of Physical Science and Technology,  Soochow University, Suzhou 215006, China}
\affiliation{Jiangsu Key Laboratory of Frontier Material Physics and Devices, Soochow University, Suzhou 215006, China}

\date{\today}

\begin{abstract}

In metallic magnets, vacancies and substitutions on nonmagnetic sites modify the electronic states that mediate exchange between local moments. Theories directly addressing disorder-modified RKKY exchange have largely focused on dilute moments, leaving collective order on a dense and intact moment lattice less understood. To examine this regime, we study single crystals of \GGG{}, in which the Gd sublattice remains fully occupied while the nonmagnetic framework contains substantial Ga substitution and a nominal vacancy concentration of 14.5\%. Despite substantial nonstoichiometry, \GGG\ remains a weak-scattering metal with robust magnetic phases and ordering scales comparable to those of other metallic Gd--Ga--Ge compounds. Density functional theory calculations reveal how local structural relaxation accommodates these defects while preserving dispersive states at the Fermi level. These results provide an experimental benchmark for the dense-moment limit and strongly constrain theoretical models of nonmagnetic disorder in RKKY magnets.

\end{abstract}

\maketitle

Magnetic ground states in quantum materials reflect a delicate balance among competing interactions. In ideal crystals, lattice geometry plays a central role in selecting the ground state, as illustrated by magnets with triangular~\cite{Shen2016}, honeycomb~\cite{Baek2017}, pyrochlore~\cite{Castelnovo2012}, and Shastry--Sutherland lattices~\cite{Shi2022}. However, there is growing recognition that quenched disorder also shapes the competition among magnetic phases~\cite{Broholm2020,Knolle2019}. Site mixing, vacancies, and bond randomness often give rise to phenomena such as spin-glass behavior \cite{Ma2018}, disorder-induced order \cite{Shi2019}, and Griffiths phases \cite{Vojta2019}. The way in which disorder affects magnetism depends fundamentally on how the magnetic moments interact. In insulating local-moment magnets, local bonding variations produce spatially varying exchange that may stabilize new magnetic states~\cite{Zhu2017,Steinhardt2021,Steinhardt2021a}. In metallic local-moment magnets, by contrast, conduction electrons mediate Ruderman--Kittel--Kasuya--Yosida (RKKY) exchange~\cite{Jensen1991,Kuebler2021}, rendering magnetic interactions sensitive to the itinerant electronic environment.

In an RKKY magnet, the location of the disorder is therefore important. Disorder on the magnetic sites, whether through randomly distributed moments in dilute magnetic alloys~\cite{Binder1986} or dilution of an established magnetic sublattice~\cite{Knafo2009}, randomizes the network of RKKY couplings and thereby promotes frustration and spin-glass behavior. Whereas disorder on nonmagnetic sites preserves the magnetic sublattice and acts indirectly through the itinerant electrons. Theories of nonmagnetic disorder in RKKY exchange have largely examined pairwise interactions between dilute impurity moments, from weak electronic disorder to Anderson localization~\cite{Lerner1993,Sobota2007}. An important unresolved question is how real materials with a dense and intact moment lattice accommodate nonmagnetic-site disorder and how this accommodation affects electronic transport and collective magnetic order.

Nonstoichiometric Gd-based intermetallics provide an appealing platform for addressing this question. The half-filled $4f^7$ shell of Gd$^{3+}$ gives $S=7/2$ and $L=0$, strongly suppressing conventional single-ion crystal-field anisotropy~\cite{ColarietiTosti2003}. Even with nearly spin-only Gd moments, these metals exhibit several forms of magnetic order, from incommensurate antiferromagnetism to field-induced phases \cite{Granado2004,Granado2006,Detlefs1996,Feng2013a,Feng2013,Feng2026}. GdAlSi~\cite{Nag2024} and GdAlGe films~\cite{Parfenov2025} have also been proposed as altermagnetic candidates. While these studies establish several routes to complex magnetism in Gd intermetallics, how nonstoichiometry affects the electronic states and competing magnetic interactions remains an important question. A thorough study of the Gd-based intermetallics thus offers a way to examine the role of nonmagnetic-site chemistry directly. 

Here, we investigate GdGa$_{0.32}$Ge$_{1.39}$ to understand how nonstoichiometry modifies conduction-electron-mediated magnetism in the dense-moment limit. Our experiments, DFT calculations, and comparisons with related Gd compounds indicate that local reorganization of the nonmagnetic framework accommodates substitutions and vacancies while preserving the fully occupied Gd sublattice, metallic conduction, and collective order. The resulting changes in local bonding and hybridization shift the balance among competing magnetic states. Our results thus provide an experimental benchmark for the dense-moment limit and strongly constrain theoretical models of nonmagnetic disorder in RKKY magnets.

\begin{figure}[t]
\centering
\includegraphics[width=\columnwidth]{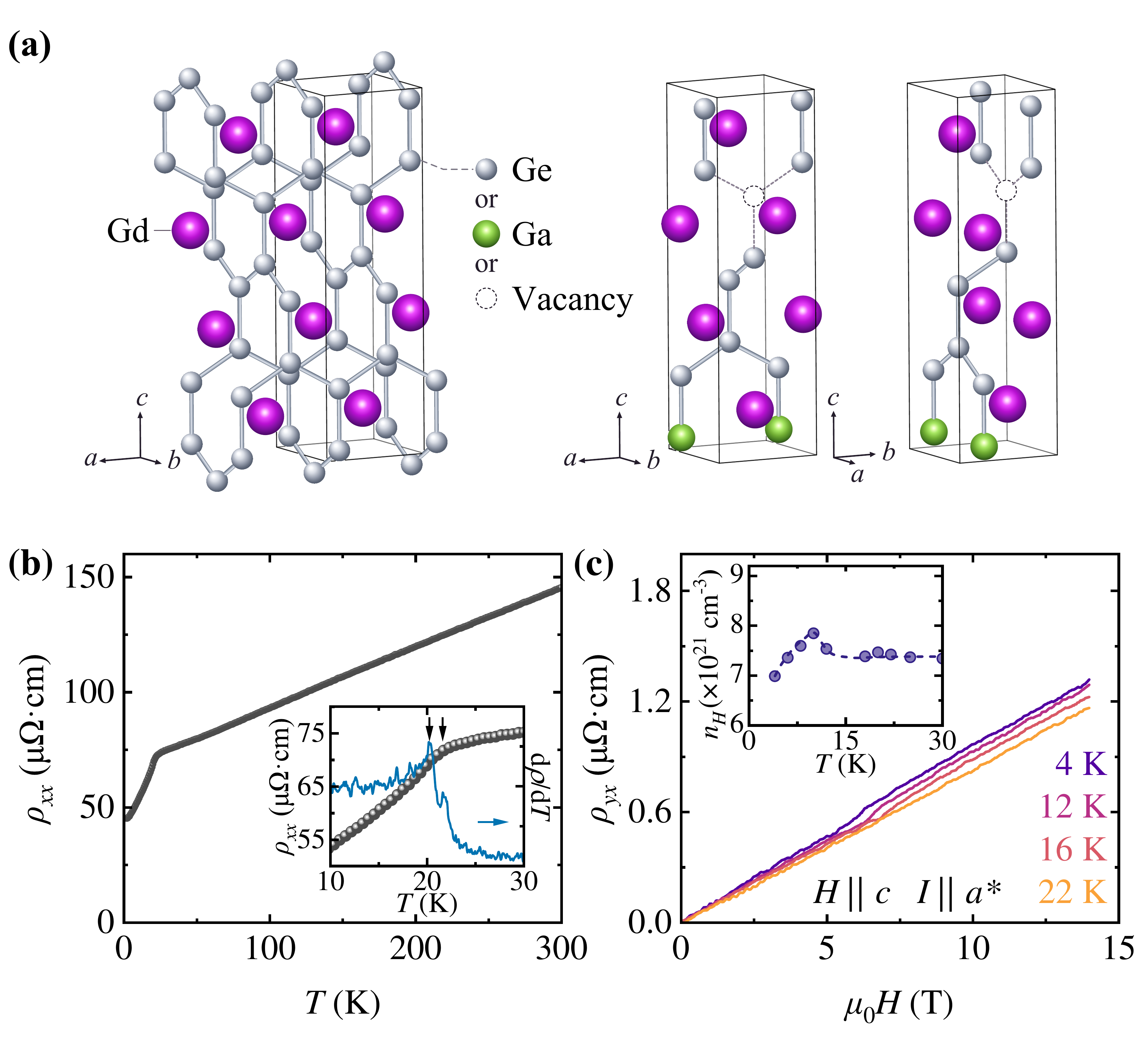}
\caption{Nonstoichiometric framework and metallic transport of \GGG. (a) Schematic of the Gd sublattice and surrounding nonmagnetic framework. (b) Zero-field longitudinal resistivity $\rho_{xx}(T)$ from 1.5 to 300~K. The inset shows the low-temperature resistivity and its temperature derivative, with arrows marking anomalies near the magnetic transitions. (c) Hall resistivity $\rho_{yx}(H)$ for $H\parallel c$ and $I\parallel a^*$ at selected temperatures. The upper-left inset shows the corresponding effective single-band carrier density. The crystallographic axes $a^*$, $b^*$, and $c$ are defined in the Supplemental Material~\cite{SupplementalMaterial}.}
\label{fig:main1}
\end{figure}

Figure~\ref{fig:main1}(a) illustrates the nonstoichiometric framework of \GGG, in which Ga substitutions and vacancies occur on the nonmagnetic Ge-based sublattice surrounding the Gd atoms. The average composition is determined by energy-dispersive x-ray spectroscopy (EDS) (\SFig{1}, \STab{1}, and \STab{2}), and it can be written as $\mathrm{Gd}(\mathrm{Ga}_{0.160}\mathrm{Ge}_{0.695}\square_{0.145})_2$, corresponding to nominal Ga and vacancy concentrations of 16.0\% and 14.5\%, respectively, relative to the ideal GdGe$_2$ framework. Several structures have been proposed for members of the Gd--Ga--Ge family~\cite{Venturini2000,Cao2025,Tobash2006}. We compared the tetragonal ThSi$_2$-type $I4_1/amd$ parent structure (No.~141) with three derivatives (\SFig{2} and \STab{3}). Our powder diffraction data favor the split-site $Imma$ model, in which a disorder-induced lattice distortion breaks the fourfold rotational symmetry of the parent structure.

Despite the substantial framework deficiency, the longitudinal resistivity exhibits metallic behavior over the entire measured temperature range [Fig.~\ref{fig:main1}(b)]. A pronounced decrease near the magnetic transitions at 20--22~K suggests a suppression of spin-disorder scattering as the Gd moments develop long-range order, indicating coupling between itinerant electrons and local moments. The Hall resistivity is dominated by a positive, nearly linear field dependence, with a weak anomalous Hall contribution emerging in the magnetically ordered state [Fig.~\ref{fig:main1}(c)]. The inset shows the temperature dependence of the effective carrier density, obtained from fits to $\rho_{yx}=R_0\mu_0H+R_s\mu_0M$ (\SFig{7})~\cite{SupplementalMaterial}. Together with the residual resistivity, the Hall coefficient yields the effective single-band estimate $k_F\ell_{\mathrm{tr}}\simeq45$, indicating relatively weak momentum relaxation~\cite{SupplementalMaterial}. 

\begin{figure}[t]
\centering
\includegraphics[width=\columnwidth]{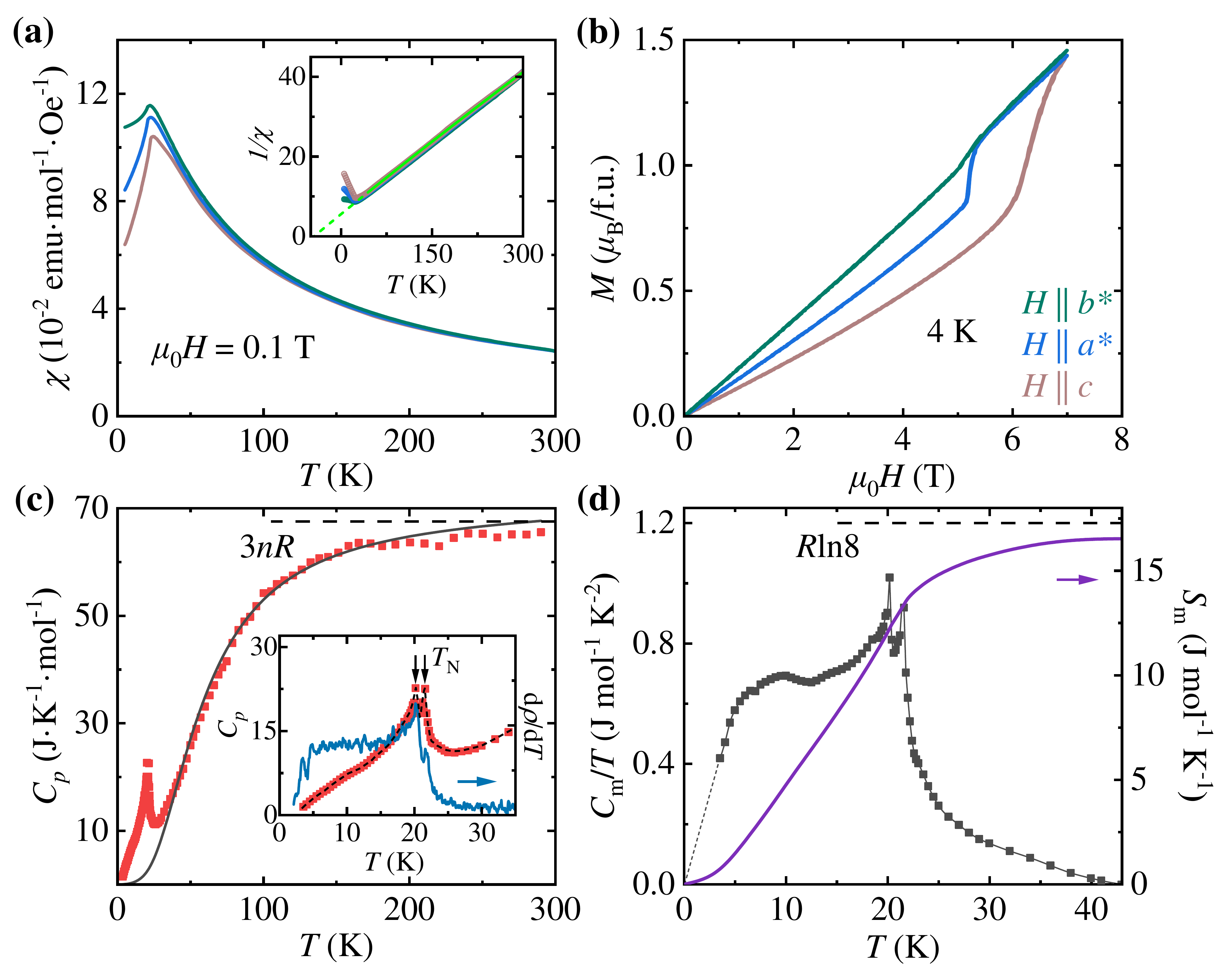}
\caption{Thermodynamic signatures of magnetic transitions. (a) Zero-field-cooled susceptibility at $\mu_0H=0.1$~T for $H\parallel a^*$, $b^*$, and $c$. Inset: inverse susceptibilities and the modified Curie--Weiss fit. Fit parameters are given in \STab{4}. 
(b) Magnetization at 4~K for fields along $a^*$, $b^*$, and $c$. 
(c) Zero-field heat capacity. The solid line shows the sum of the fitted electronic and phonon contributions. Subtracting this background from the measured heat capacity gives the magnetic heat capacity $C_m$. The inset compares $C_p$ and $\mathrm d\rho_{xx}/\mathrm dT$ near the successive transitions. 
(d) Temperature dependence of $C_m/T$ (left) and integrated magnetic entropy $S_m$ (right).
}
\label{fig:main2}
\end{figure}

The high-temperature susceptibility follows Curie--Weiss behavior [Fig.~\ref{fig:main2}(a), \SFig{3}], yielding an effective moment of approximately $7.98\,\mu_{\mathrm B}$/Gd, close to the free-ion Gd$^{3+}$ value of $7.94\,\mu_{\mathrm B}$ (\STab{4}). This agreement indicates that well-developed $4f^7$ local moments are retained despite the nonstoichiometric chemical environment. The negative Curie--Weiss temperature, $\Theta_{\mathrm{CW}}\simeq-45$~K, indicates predominantly antiferromagnetic interactions. A weak susceptibility anisotropy is already visible at 300~K, grows gradually on cooling, and increases sharply upon entering the antiferromagnetic state, despite the nearly spin-only character of the Gd moments.

\begin{figure*}[t]
\centering
\includegraphics[width=\textwidth]{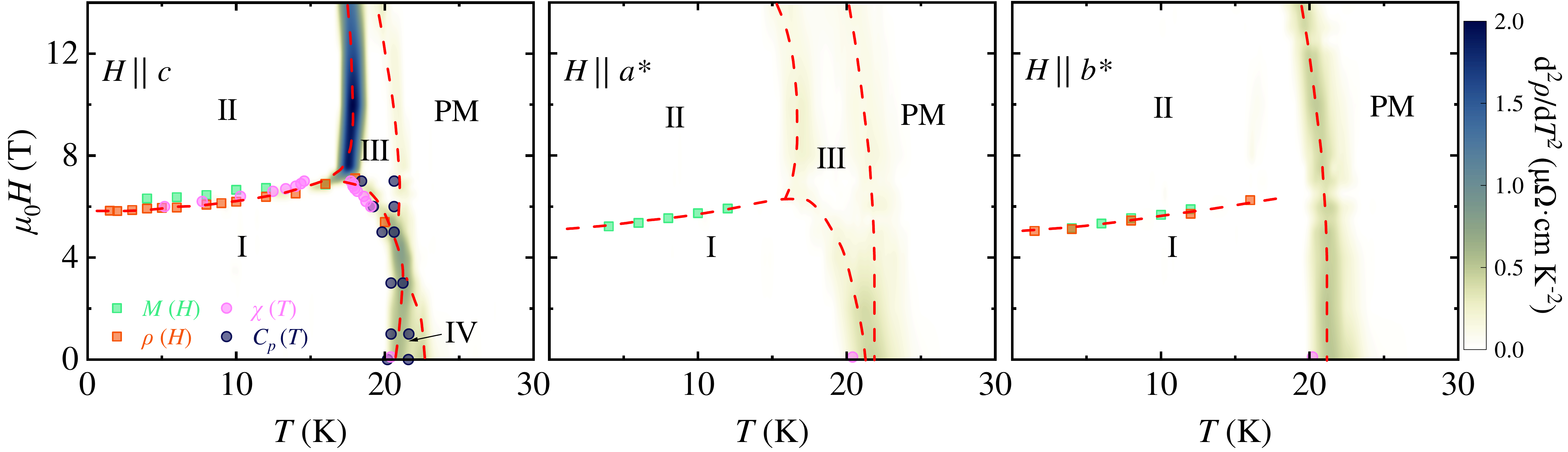}
\caption{Field--temperature phase diagrams for $H\parallel c$, $a^*$, and $b^*$. Color maps show the second temperature derivative of the longitudinal resistivity (\SFig{6}). Red circles, green squares, yellow squares, and blue circles indicate anomalies from $\chi(T)$, $M(H)$, $\rho(H)$, and $C_p(T)$, respectively~\cite{SupplementalMaterial}. PM denotes the paramagnetic regime, and regions I--IV denote the different magnetically ordered phases. Dashed lines are guides to the eye. 
}
\label{fig:main3}
\end{figure*}

Indeed, the field-dependent magnetization reveals pronounced anisotropy in the antiferromagnetic state [Fig.~\ref{fig:main2}(b) and \SFig{4}], consistent with the anisotropic response observed in magnetotransport (\SFig{5} and \SFig{6}). At 4~K, a prominent spin-flop-like transition occurs near 6~T for $H\parallel c$, whereas the corresponding anomaly is weak near 5~T for $H\parallel a^*$ and even weaker for $H\parallel b^*$. Even at 7~T, the magnetization reaches only about $1.4\,\mu_{\mathrm B}$/Gd, far below the $7\,\mu_{\mathrm B}$ saturation moment expected for Gd$^{3+}$ and similar to the unsaturated response in GdAuGe~\cite{ram2023c}. This indicates that substantial antiferromagnetic exchange persists above the spin-flop field, requiring much higher fields for full polarization. 

Heat capacity resolves two successive bulk transitions near 22 and 20~K [Fig.~\ref{fig:main2}(c), \SFig{8}], consistent with corresponding anomalies in $\mathrm d\rho_{xx}/\mathrm dT$. The lower transition suggests a rearrangement of the ordered moments, reminiscent of the secondary magnetic transitions in GdNi$_2$B$_2$C~\cite{Detlefs1996} and GdSi~\cite{Feng2013}. The magnetic entropy approaches the $R\ln8$ expected for Gd$^{3+}$ [Fig.~\ref{fig:main2}(d)], indicating full participation of the Gd moments. 

Figure~\ref{fig:main3} summarizes the $H-T$ phase diagrams of \GGG. At low fields for $H\parallel c$, the transitions near 22 and 20~K bound a narrow intermediate phase (IV) above the low-$T$ antiferromagnetic phase (I). The IV--I transition is consistent with a spin reorientation similar to that between the collinear and planar incommensurate phases of GdSi~\cite{Feng2013a,Feng2013}. Similar transitions also occur in Gd$_3$Ge$_5$~\cite{Tobash2006} and GdGa$_2$~\cite{Ohara1996} at opposite ends of the Gd--Ga--Ge composition range. Given the weak single-ion anisotropy of Gd$^{3+}$, dipolar interactions and spin-orbit coupling in the conduction bands may help select the preferred moment direction~\cite{ColarietiTosti2003}. Increasing field induces a spin-flop-like transition into phase II, while an additional narrow phase (III) emerges near the upper ordering boundary for $H\parallel c$ and $H\parallel a^*$. At low temperatures, the I--II boundary shifts to higher fields on warming for all three field directions and appears to terminate at phase III, consistent with theoretical bicritical phase diagrams for a field along the easy axis~\cite{Kosterlitz1976,Aharony2022a}.

The magnetic ordering scale remains surprisingly robust across the Gd--Ga--Ge family despite large changes in the nonmagnetic framework. Among the vacancy-bearing compositions~\cite{Venturini2000,Tobash2006}, the nominal Ga fraction ranges from 0 to 61.8\% and the vacancy fraction from 2.9 to 16.7\% (\STab{5}). Nevertheless, $T_{\mathrm N}$ remains between 15 and 30~K, $\Theta_{\mathrm{CW}}$ remains negative and of order tens of kelvin, and $\mu_{\mathrm{eff}}$ stays close to the free-ion value for Gd$^{3+}$. The stable local moment and comparable ordering and Curie--Weiss scales indicate that the collective magnetic interactions remain effective across these compositional changes. The Ga-only end member GdGa$_2$~\cite{Ohara1996} orders within the same temperature range. Crystals reported as GdGaGe~\cite{Cao2025} also exhibit a spin-flop transition, with $T_{\mathrm N}$, $\Theta_{\mathrm{CW}}$, and residual resistivity close to those of \GGG. Beyond this family, the other Gd intermetallics in \STab{5} likewise combine metallic transport with antiferromagnetic order on comparable temperature scales, although their residual resistivities vary widely. The multiple field-induced phases in GdAuGe~\cite{ram2023c} and GdAl$_2$Ge$_2$~\cite{Feng2026} further show that competing magnetic states persist across distinct nonmagnetic frameworks.

\begin{figure*}[t]
\centering
\includegraphics[width=0.94\textwidth]{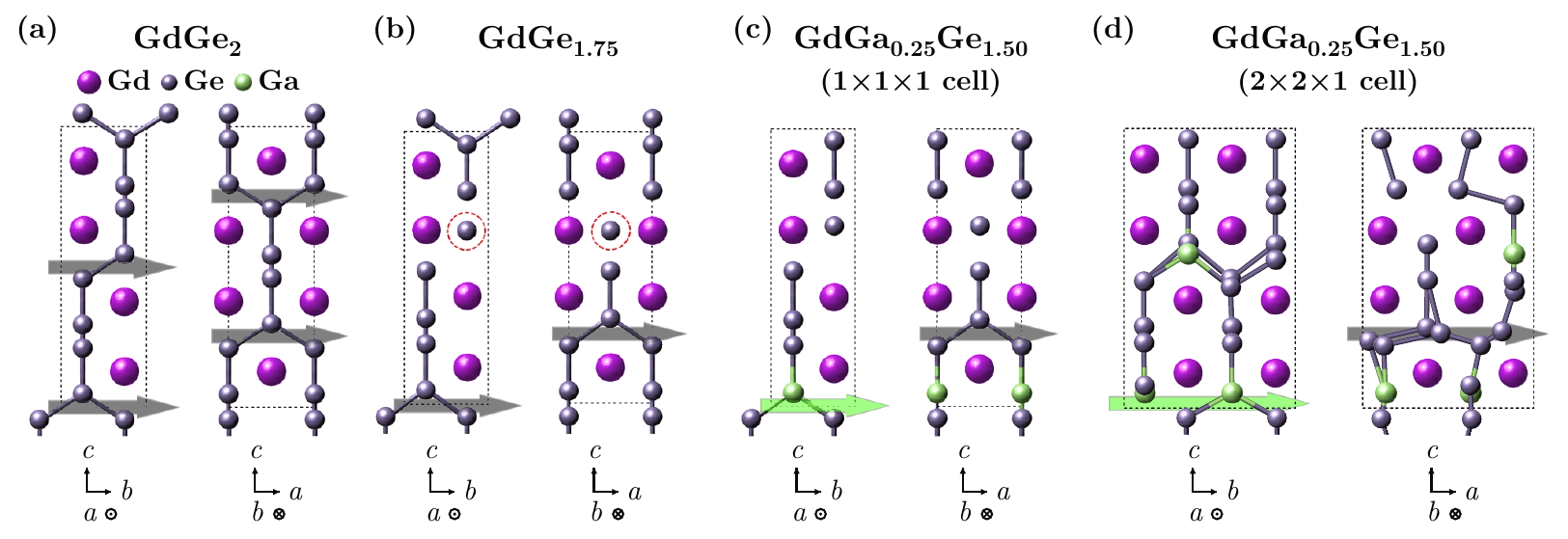}
\caption{
DFT-relaxed defect structures. (a) Vacancy-free GdGe$_2$. (b) GdGe$_{1.75}$ with one Ge vacancy. (c,d) Lowest-energy GdGa$_{0.25}$Ge$_{1.50}$ arrangements in $1\times1\times1$ and $2\times2\times1$ cells, respectively,  with one Ge atom replaced by Ga in each $1\times1\times1$ unit. Gray and green arrows indicate Ge--Ge--Ge and Ge--Ga--Ge chains, respectively, corresponding to the preferred in-plane conduction channels. Purple, gray, and green spheres denote Gd, Ge, and Ga.
}
\label{fig:main4}
\end{figure*}

The robust magnetic energy scale across the Gd--Ga--Ge family coexists with several competing phases in \GGG\ [Fig.~\ref{fig:main3}], suggesting that nonstoichiometry preserves the overall exchange scale while modifying the relative stability of the ordered states. To examine its structural origin, Fig.~\ref{fig:main4} compares DFT models derived from the tetragonal GdGe$_2$ framework. Starting from vacancy-free GdGe$_2$ [Fig.~\ref{fig:main4}(a)], removing one Ge atom per four Gd atoms gives GdGe$_{1.75}$ [Fig.~\ref{fig:main4}(b)]. The two symmetry-related initial vacancy positions relax to the same structure, with a neighboring Ge atom moving toward the center of the adjacent tetrahedron. Vacancy relaxation alone therefore preserves the equivalence between the $a$ and $b$ directions. Adding one Ga substitution at the same vacancy concentration gives GdGa$_{0.25}$Ge$_{1.50}$, which approximates \GGG. Its lowest-energy arrangement within the $1\times1\times1$ cell [Fig.~\ref{fig:main4}(c)] forms Ge--Ge--Ge chains along $a$ and Ge--Ga--Ge chains along $b$, showing that Ga substitution selects an in-plane bonding anisotropy. To test whether this motif survives beyond the constrained $1\times1\times1$ periodicity, we examined 22 defect arrangements in a $2\times2\times1$ cell containing four sub-cells, each with one vacancy and one Ga substitution. The lowest-energy arrangement is shown in Fig.~\ref{fig:main4}(d). This defect arrangement induces displacements of the Ge and Ga atoms along the $a$ direction, thereby preserving the in-plane bonding anisotropy. Other configurations with nearby energies exhibit similar bonding anisotropy and dispersive bands crossing the Fermi level (see Supplemental Material~\cite{SupplementalMaterial}), and the experimentally observed macroscopic in-plane anisotropy may thus arise from their coexistence.

The local rearrangements revealed by DFT provide a microscopic mechanism for this broader compositional accommodation. Across this family, increasing Ga content is accompanied by fewer vacancies, which compensates for the lower valence-electron contribution of Ga relative to Ge and maintains a nearly constant electron count per formula unit~\cite{Venturini2000}. At the Ga-free end of the series, Gd$_3$Ge$_5$ accommodates its Ge deficiency through long-range vacancy ordering~\cite{Tobash2006}. Together, these results show that the nonmagnetic framework accommodates nonstoichiometry through changes in site occupancy, vacancy order, and local bonding. In \GGG, these rearrangements leave the Gd sublattice intact and retain metallic states at the Fermi level, preserving both the density of local moments and the itinerant states required for RKKY exchange. Together with the weak carrier scattering observed experimentally, this provides a microscopic basis for the surprising robustness of RKKY order against disorder on the nonmagnetic sublattice. 

Existing theories most directly relevant to this problem examine pairwise RKKY interactions between dilute impurity moments, from weak electronic disorder to Anderson localization. For dilute moments in a weakly disordered metal, the disorder-averaged interaction is exponentially suppressed beyond the electronic mean free path, while its root-mean-square magnitude retains an algebraic decay~\cite{Lerner1993}. In the same dilute-moment setting, Anderson localization exponentially suppresses the typical long-range interaction~\cite{Sobota2007}. These treatments therefore leave open how collective order survives on a dense-moment lattice when disorder resides in the electronic host. Our results on \GGG\ address this gap because the Gd sublattice remains fully occupied while substantial Ga substitution and vacancies reside on the nonmagnetic framework. An effective single-band estimate of $k_F\ell_{\mathrm{tr}}\simeq45$ places the system in the weak-scattering metallic regime, while comparable magnetic scales across the Gd--Ga--Ge family show that the characteristic exchange scale remains robust despite wide variations in Ga and vacancy concentrations. DFT helps explain this robustness through local relaxation that preserves the Gd sublattice and dispersive states at the Fermi level. 

The resulting combination of an intact moment lattice and locally modified bonding in \GGG\ has a close analogue in bond-disordered magnets, in which variations in exchange reorganize collective order without diluting the magnetic moments~\cite{Uematsu2019,Kimchi2018}. In \GGG, this physics occurs in a metal, where the disordered framework also supports the electronic states mediating RKKY exchange. These results provide an experimental benchmark for the underexplored dense-moment limit and strongly constrain theoretical models of nonmagnetic disorder in RKKY magnets. The broader importance of nonmagnetic-site chemistry is evident in heavy-fermion systems, where substitution tunes magnetic order near quantum criticality~\cite{Custers2003}, and in cuprates, where changes in the chemical environment of the Cu planes reorganize superconductivity, charge order, and spin order while preserving the Cu sublattice~\cite{Keimer2015,Shi2020,Shi2020a}. These examples establish changes outside the moment-bearing sublattice as a general route to tuning collective phases.

A portion of this work was carried out at the Synergetic Extreme Condition User Facility (SECUF). This work was supported by National Natural Science Foundation of China (No. 12174277 and No. 12274309), Beijing National Laboratory for Condensed Matter Physics (No. 2024BNLCMPKF011) and the Open Research Fund of State Key Laboratory of Quantum Functional Materials (No. QFM2025KF007). Z.S. also acknowledges support from Jiangsu Specially Appointed Professors Program.

%

\end{document}